\documentclass[journal]{IEEEtran}

\usepackage{url}

\usepackage{amssymb}
\usepackage{graphicx}
\usepackage{amsmath}
\usepackage{multirow}

\begin{document}

\title{RepMAP: Representation-Space MAP Training for ASR-Oriented Speech Enhancement}

\author{Jiadong Zhao, Leyan Yang, Xiaobin Rong, \IEEEmembership{Member, IEEE}, Jiancheng Tao, Jing Lu, \IEEEmembership{Senior Member, IEEE}
\thanks{This work was supported by the National Natural Science Foundation of China with Grant No. 12674570. (\textit{Corresponding author: Jing Lu.}) }
\thanks{The authors are with the Key Laboratory of Modern Acoustics, Nanjing University, Nanjing 210093, China, and also with NJU-Horizon Intelligent Audio Lab, Horizon Robotics, Beijing 100094, China (e-mail: jiadong.zhao@smail.nju.edu.cn; leyan.yang@smail.nju.edu.cn; xiaobin.rong@smail.nju.edu.cn; jctao@nju.edu.cn; lujing@nju.edu.cn).}
}

\maketitle

\begin{abstract}
Speech enhancement can introduce processing artifacts that degrade automatic speech recognition (ASR), motivating training objectives aligned with recognition performance. Existing representation matching losses rely on clean-reference supervision without explicitly modeling a prior over the enhanced representations. We propose RepMAP, a maximum a posteriori training objective defined in the representation space of a frozen encoder. Under Gaussian assumptions, RepMAP combines a clean-reference likelihood with a conditional prior centered on the representation of a partially noisy reference. Experimental results show that RepMAP reduces word error rates compared with clean-reference representation matching and other signal-domain objectives. Further analysis reveals reduced processing artifacts alongside increased residual noise. The recognition gains persist across enhancement architectures and noise conditions and are particularly pronounced on ASR backends not used during training.
\end{abstract}


\IEEEpeerreviewmaketitle

\section{Introduction}

\IEEEPARstart{S}{peech} enhancement (SE) aims to recover clean speech from recordings corrupted by background noise~\cite{Loizou2007SpeechEnhancement}. Advances in deep neural networks have substantially improved speech quality and intelligibility~\cite{DPCRN,deepfilternet,tfgridnet,GTCRN}, making SE a widely used front end for automatic speech recognition (ASR) in adverse acoustic conditions~\cite{chao2021TENET,zhang2023USES,lee2023D4AM}. However, conventional SE objectives mainly emphasize noise suppression and signal reconstruction, which are not necessarily aligned with downstream ASR performance~\cite{wang2020distortion,ochiai2024ABSDR}. Nonlinear enhancement may introduce processing artifacts or distort speech cues important for recognition, so improvements in conventional enhancement metrics do not necessarily translate into lower word error rate (WER).

To address this mismatch, prior work has developed several strategies. Joint optimization uses recognition objectives to guide enhancement~\cite{gao2015jointtraining,Chang2022e2e}, while mimic loss transfers phonetic information by matching the outputs of a frozen acoustic model on enhanced and clean speech~\cite{bagchi2018mimic,plantinga2020phonetic,lu2023BPC}. Both approaches rely on recognition losses or acoustic-model outputs for supervision, potentially coupling enhancement to the ASR models used during training. Another line of work designs signal-domain objectives to penalize processing artifacts and distortions detrimental to ASR~\cite{ochiai2024ABSDR,kim2026DDC}. Although these objectives explicitly address ASR-related distortions, they optimize signal-domain criteria rather than directly matching representations associated with downstream recognition. More recently, self-supervised learning (SSL) models have enabled representation-level supervision by minimizing the mean squared error (MSE) between enhanced and clean speech representations, showing its potential to improve downstream ASR performance~\cite{sato2023sslmse,meghanani2026PositionInvariant}.

Under an isotropic Gaussian error model, representation MSE corresponds to maximum-likelihood (ML) estimation. It encourages the enhanced representation to match the clean-reference representation, but does not explicitly account for prior information about the target representation. Maximum a posteriori (MAP) estimation combines the likelihood with a prior distribution, allowing prior information to constrain the estimate beyond clean-reference matching and potentially limit enhancement-induced distortions. MAP-based strategies have been explored for SE~\cite{Tsao2016GMAPA,fang2022A-MAP,li2025map}. However, these methods regularize waveform or spectral estimates, leaving prior modeling in the representation space unaddressed.

In this letter, we propose a representation-space MAP (RepMAP) training objective, which extends representation-level supervision by incorporating a conditional prior into an ASR-oriented representation space. The objective combines a Gaussian likelihood for clean-speech representations with a conditional prior constructed from a partially noisy reference. Experiments show that RepMAP achieves lower WER than the evaluated signal-domain objectives and conventional representation MSE, while noise-artifact analysis reveals reduced processing artifacts. The gains are particularly pronounced on unseen ASR backends and persist across SE architectures and noise conditions.

\begin{figure*}[t]
    \centering
    \includegraphics[width=0.8\textwidth]{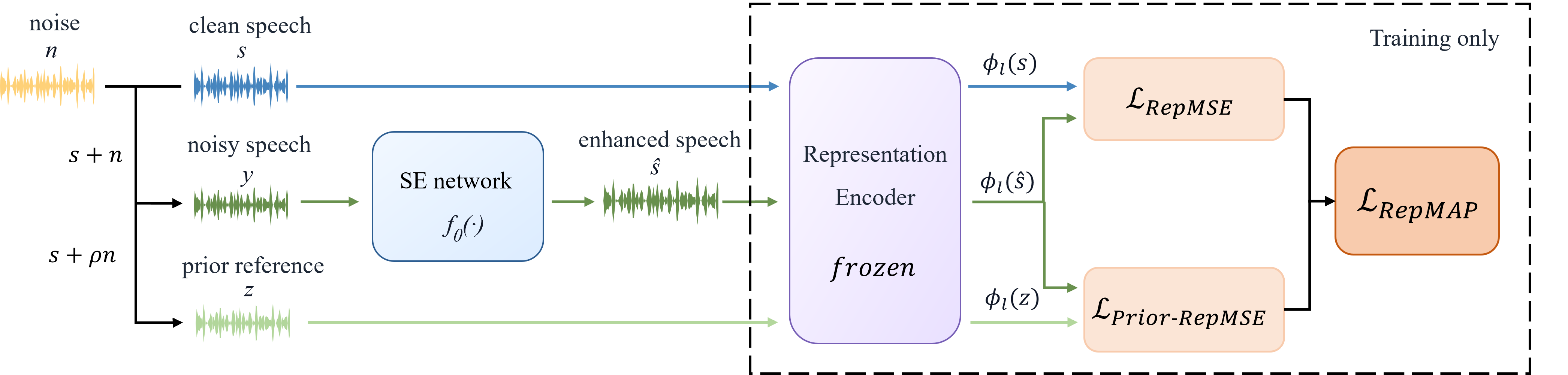}
    \caption{Overview of the proposed RepMAP framework.}
    \label{fig:framework}
\end{figure*}

\section{Method}

\subsection{Problem Formulation and Representation Likelihood}

Consider a noisy speech signal
\begin{equation}
\mathbf{y}=\mathbf{s}+\mathbf{n},
\end{equation}
where $\mathbf{s}$ and $\mathbf{n}$ denote clean speech and additive noise, respectively. An SE model $f_{\theta}$ estimates the clean speech as
\begin{equation}
\hat{\mathbf{s}}=f_{\theta}(\mathbf{y}),
\end{equation}
where $\theta$ represents the trainable parameters.

To define the estimation problem in the representation space, we employ a frozen representation encoder $\phi(\cdot)$ and define the enhanced and clean speech representations as
\begin{equation}
\mathbf{H}=\phi(\hat{\mathbf{s}}),\quad
\mathbf{H}_s=\phi(\mathbf{s}),
\end{equation}
where $\mathbf{H},\mathbf{H}_s\in\mathbb{R}^{T\times D}$ denote the representations with $T$ frames and $D$ feature dimensions. The encoder parameters are fixed, and only the SE model is optimized during training.

Under an isotropic Gaussian model with variance $\sigma_l^2$ for the representation error, maximizing the clean-reference likelihood is equivalent, up to a positive scaling factor and an additive constant, to minimizing
\begin{equation}
\mathcal{L}_{\mathrm{RepMSE}}
=
\|\mathbf{H}-\mathbf{H}_s\|_F^2.
\end{equation}
Thus, conventional representation MSE can be interpreted as maximum likelihood (ML) estimation in the representation space. However, this likelihood-only objective does not incorporate additional prior information that may further constrain the estimated representation.

\subsection{Conditional Prior and MAP Training Objective}

Maximum a posteriori (MAP) estimation extends ML estimation by incorporating prior information about the estimated variable. In SE, this prior provides a reference-dependent preference over candidate enhanced speech, complementing the clean-reference likelihood.

Seeking a prior that favors speech with attenuated noise without the artifacts induced by SE, we construct a partially noisy reference:
\begin{equation}
\mathbf{z}=\mathbf{s}+\rho\mathbf{n},
\qquad 0<\rho<1,
\end{equation}
where $\rho$ controls the retained noise amplitude~\cite{li2025map}. Its representation is given by
\begin{equation}
\mathbf{H}_z=\phi(\mathbf{z}).
\end{equation}

We model the clean-reference likelihood as depending only on the estimated representation, while $\mathbf{H}_z$ influences the estimate through the conditional prior. This factorization is expressed as
\begin{equation}
p(\mathbf{H}_s|\mathbf{H},\mathbf{H}_z)
=
p(\mathbf{H}_s|\mathbf{H}).
\end{equation}
Bayes' rule gives the posterior distribution
\begin{equation}
\begin{aligned}
p(\mathbf{H}|\mathbf{H}_s,\mathbf{H}_z)
&\propto
p(\mathbf{H}_s|\mathbf{H})
p(\mathbf{H}|\mathbf{H}_z).
\end{aligned}
\end{equation}
The posterior combines the likelihood of matching the clean reference with the prior preference for the partially noisy reference. Assuming a conditional Gaussian prior centered at
$\mathbf{H}_z$ with variance $\sigma_p^2$, MAP estimation
is equivalent to minimizing
\begin{equation}
\mathcal{L}_{\mathrm{RepMAP}}
=
\|\mathbf{H}-\mathbf{H}_s\|_F^2
+
\alpha\|\mathbf{H}-\mathbf{H}_z\|_F^2,
\end{equation}
where
$\alpha={\sigma_l^2}/{\sigma_p^2}$
controls the relative contribution of the prior term. A larger $\alpha$ corresponds to a smaller prior variance and a stronger preference toward the conditional reference representation. Unlike signal-domain MAP objectives, both terms are defined in the ASR-oriented representation space. The overall training framework is illustrated in Fig.~\ref{fig:framework}.

To further interpret the optimization objective, completing the square yields
\begin{equation}
\begin{aligned}
\mathcal{L}_{\mathrm{RepMAP}}
={}&(1+\alpha)
\left\|
\mathbf{H}-
\frac{\mathbf{H}_s+\alpha\mathbf{H}_z}{1+\alpha}
\right\|_F^2\\
&+\frac{\alpha}{1+\alpha}
\|\mathbf{H}_s-\mathbf{H}_z\|_F^2.
\end{aligned}
\label{eq:repmap_center}
\end{equation}

Since the second term in Eq.~(\ref{eq:repmap_center}) is independent of the SE model parameters, it does not affect the optimization. The decomposition shows that the conditional prior shifts the clean-reference target toward $\mathbf H_z$, with its contribution weighted by $\alpha/(1+\alpha)$. The conditional prior relaxes the strict clean-reference matching constraint, potentially reducing enhancement-induced artifacts.

\section{Experimental Setup}
\subsection{Datasets}

The SE models are trained on approximately 2,000 h of data from the 3rd Deep Noise Suppression Challenge (DNS3)~\cite{2021DNSChallenge}, with training mixtures generated at SNRs uniformly sampled from $-5$ to $15$ dB. No additional reverberation is introduced. We selected 1,000 clean 10-s utterances from the LibriSpeech test-clean split for the test set, enabling WER evaluation~\cite{librispeech}. Each clean utterance is mixed with noise from either DNS3 or WHAM!~\cite{2019WHAM!} under two SNR ranges, $[-5,15]$ dB and $[-15,5]$ dB. For the DNS3 test set, noise samples excluded from training are used, whereas the WHAM! test set serves as the mismatch test set. Every utterance is sampled at 16 kHz.

\subsection{SE Models and Training Configurations}

Two SE architectures with complementary characteristics are adopted for evaluation. We use a causal TF-GridNet variant, which serves as a strong discriminative backbone~\cite{tfgridnet}, and a modified CoFi-Lite variant, which is suitable for edge deployment~\cite{cofilite}. Both are configured for causal processing to support real-time streaming. The STFT pipeline uses a square-root Hann window of 512 samples, a hop size of 256 samples, and an FFT size of 512. The source code will be made publicly available upon acceptance.

Both architectures are trained in two stages. The first stage uses the hybrid loss combining time-domain and frequency-domain objectives (TFhybrid) for 200 epochs to obtain an initialization checkpoint. In the second stage, each model variant is fine-tuned for 100 epochs using its assigned training objective. All second-stage variants of the same architecture start from the same first-stage checkpoint and use the same training budget.

Both stages use Adam with linear warm-up followed by cosine learning-rate decay~\cite{Adam}. The learning rate decays from $10^{-3}$ to $10^{-6}$ in the first stage, with warm-up over the first 10\% of training steps. In the second stage, the learning rate ranges from $10^{-4}$ to $10^{-6}$, with a 5\% warm-up period.

\subsection{Compared Training Objectives}

The TFhybrid objective combines waveform-level SI-SNR loss with magnitude and complex spectral losses~\cite{GTCRN,cofilite}:
\begin{equation}
\mathcal{L}_{\mathrm{TFhybrid}}
=\lambda_{\mathrm{SI}}\mathcal{L}_{\mathrm{SISNR}}
+(1-\beta)\mathcal{L}_{\mathrm{mag}}+\beta\left(
\mathcal{L}_{\mathrm{R}}+
\mathcal{L}_{\mathrm{I}}
\right)
\end{equation}
where $\lambda_{\mathrm{SI}}=0.01$ and $\beta=0.3$. The first-stage checkpoint is evaluated as the baseline (TFhybrid-PT). 

For second-stage comparison, TFhybrid-FT continues training with the TFhybrid objective. TFhybrid-MAP combines the original objective with its MAP-based counterpart at a 1:1 ratio, following~\cite{li2025map}. We also evaluate AB-SDR~\cite{ochiai2024ABSDR} and Dynamic Distortion Control (DDC)~\cite{kim2026DDC} as signal-domain objectives designed for ASR-oriented speech enhancement.

For representation-based supervision, PT-RepMSE uses pretrained HuBERT-Large~\cite{hubert_pretrained,hsu2021hubert}, whereas RepMSE uses its ASR-fine-tuned counterpart~\cite{hubert_asr_ft}. Both minimize the MSE between enhanced and clean speech representations extracted from the 24th Transformer layer (L24), following prior work~\cite{sato2023sslmse,meghanani2026PositionInvariant}. We also evaluate Prior-RepMSE, which minimizes the representation MSE between enhanced speech and a partially noisy reference $\mathbf{z}=\mathbf{s}+\rho\mathbf{n}$. We denote the SNR increase of $\mathbf{z}$ relative to the original mixture by $\Delta$, giving $\rho=10^{-\Delta/20}$. RepMAP combines RepMSE as the clean-reference likelihood with Prior-RepMSE as the conditional-prior term in the MAP objective, with the relative weight controlled by $\alpha$. Unless otherwise specified, we use $\Delta=5$ dB ($\rho=10^{-5/20}$) and $\alpha=0.5$. Prior sensitivity is evaluated by varying $\Delta\in\{0,2.5,5,10\}$ dB at fixed $\alpha=0.5$, and $\alpha\in\{0.25,0.5,0.75,1.0\}$ at fixed $\Delta=5$ dB.

\subsection{ASR Backends and Evaluation Metric}

We evaluate recognition performance using three ASR backends. HuBERT-CTC uses the ASR-fine-tuned HuBERT-Large checkpoint whose encoder also serves as the representation teacher. The other backends are Parakeet-CTC 0.6B~\cite{rekesh2023fastconformer,parakeet_ctc_06b} and Whisper large-v3~\cite{radford2023whisper,whisper_large_v3}, which serve as unseen ASR backends for evaluating cross-backend generalization. Recognition performance is measured by
\begin{equation}
\mathrm{WER}=\frac{S+D+I}{N},
\end{equation}

where $S$, $D$, and $I$ denote the numbers of substitutions, deletions, and insertions, respectively, and $N$ is the number of words in the reference transcript. Lower WER indicates better recognition performance.

\begin{table*}[t]
\centering
\caption{WER (\%) across SE architectures, ASR backends, and noise conditions.}
\label{tab:main_wer}
\fontsize{8.5}{9}\selectfont
\setlength{\tabcolsep}{1.8pt}
\renewcommand{\arraystretch}{1.3}

\begin{tabular}{llcccccc|cccccc}
\hline
& & \multicolumn{6}{c|}{DNS3 noise}
& \multicolumn{6}{c}{WHAM! noise} \\
\cline{3-14}
SE Model & Objective
& \multicolumn{2}{c}{HuBERT-CTC}
& \multicolumn{2}{c}{Parakeet-CTC}
& \multicolumn{2}{c|}{Whisper large-v3}
& \multicolumn{2}{c}{HuBERT-CTC}
& \multicolumn{2}{c}{Parakeet-CTC}
& \multicolumn{2}{c}{Whisper large-v3} \\

& & $[-5,15]$ & $[-15,5]$
& $[-5,15]$ & $[-15,5]$
& $[-5,15]$ & $[-15,5]$
& $[-5,15]$ & $[-15,5]$
& $[-5,15]$ & $[-15,5]$
& $[-5,15]$ & $[-15,5]$ \\
\hline
-- & Clean
& \multicolumn{2}{c}{1.82} & \multicolumn{2}{c}{1.78} & \multicolumn{2}{c|}{3.14}
& \multicolumn{2}{c}{1.82} & \multicolumn{2}{c}{1.78} & \multicolumn{2}{c}{3.14} \\

-- & Noisy
& 12.30 & 38.74 & 6.76 & 29.42 & 4.97 & 20.20
& 17.74 & 59.89 & 12.85 & 51.55 & 7.24 & 39.38 \\

\hline

\multirow{3}{*}{TF-GridNet}
& TFhybrid-PT
& 4.86 & 18.78 & 4.79 & 17.91 & 5.11 & 18.92
& 12.43 & 52.96 & 10.49 & 46.47 & 10.86 & 47.24 \\
& RepMSE
& 3.35 & 13.84 & 3.44 & 13.46 & 4.43 & 14.56
& 7.15 & 40.02 & 6.29 & 37.71 & 6.55 & 36.92 \\
& RepMAP ($\alpha=0.5$)
& \textbf{3.28} & \textbf{13.80}
& \textbf{3.19} & \textbf{13.36}
& \textbf{3.69} & \textbf{13.67}
& \textbf{6.97} & \textbf{39.40}
& \textbf{5.99} & \textbf{37.10}
& \textbf{5.90} & \textbf{36.40} \\
\hline
\multirow{3}{*}{CoFi-Lite}
& TFhybrid-PT
& 6.08 & 22.89 & 5.61 & 21.15 & 6.11 & 22.15
& 15.92 & 59.04 & 13.02 & 49.59 & 12.10 & 50.35 \\
& RepMSE
& 4.15 & \textbf{16.45} & 3.98 & 16.01 & 4.97 & 18.78
& 9.55 & 45.35 & 8.53 & 42.94 & 7.97 & 41.04 \\
& RepMAP ($\alpha=0.5$)
& \textbf{4.14} & 16.65
& \textbf{3.90} & \textbf{15.79}
& \textbf{4.66} & \textbf{16.67}
& \textbf{9.05} & \textbf{44.07}
& \textbf{7.98} & \textbf{41.93}
& \textbf{6.85} & \textbf{39.21} \\
\hline
\end{tabular}
\end{table*}

\begin{table}[t]
\centering
\caption{Comparison of Training Objectives and Prior Components (WER \%; SNR range $[-5,15]$ dB).}
\label{tab:loss_ablation}
\fontsize{7.5}{8}\selectfont
\setlength{\tabcolsep}{5pt}
\renewcommand{\arraystretch}{1.3}
\begin{tabular}{p{2.25cm}cc|cc}
\hline
Objective
& \multicolumn{2}{c|}{DNS3}
& \multicolumn{2}{c}{WHAM!} \\

& HuBERT-CTC & Whisper
& HuBERT-CTC & Whisper \\
\hline
TFhybrid-PT
& 4.86 & 5.11 & 12.43 & 10.86 \\

TFhybrid-FT
& 4.73 & 5.09 & 10.11 & 8.74 \\

TFhybrid-MAP
& 4.15 & 4.89 & 8.92 & 6.59 \\

AB-SDR
& 4.20 & 4.68 & 9.14 & 6.82 \\

DDC
& 4.54 & 5.47 & 9.80 & 8.42 \\
\hline
PT-RepMSE
& 4.06 & 4.57 & 8.92 & 8.37 \\

RepMSE
& 3.35 & 4.43 & 7.15 & 6.55 \\

Prior-RepMSE
& 6.29 & 3.71 & 9.10 & 5.97 \\
\hline
RepMAP ($\alpha=0.5$)
& \textbf{3.28} & \textbf{3.69}
& \textbf{6.97} & \textbf{5.90} \\
\hline
\end{tabular}
\end{table}

\begin{table}[t]
\centering
\caption{Sensitivity to prior weight and reference SNR (WER \%; paired values correspond to test SNRs $[-5,15]/[-15,5]$ dB).}
\label{tab:prior_sensitivity}
\fontsize{7.5}{8}\selectfont
\setlength{\tabcolsep}{5pt}
\renewcommand{\arraystretch}{1.3}

\begin{tabular}{c|cc|cc}
\hline
\multicolumn{5}{l}{\textit{(a) Prior-weight sensitivity ($\Delta=5$ dB)}} \\
\hline
$\alpha$
& DNS3 & WHAM!
& \multicolumn{2}{c}{WHAM!} \\
& \multicolumn{2}{c|}{HuBERT-CTC} 
& Parakeet & Whisper \\
\hline
0.25
& 3.31/\textbf{13.44}
& 7.09/40.12
& 6.12/37.27
& 6.53/36.67 \\

0.5
& \textbf{3.28}/13.80
& \textbf{6.97}/\textbf{39.40}
& 5.99/\textbf{37.10}
& 5.90/36.40 \\

0.75
& 3.57/14.89
& 7.04/40.03
& 5.95/37.59
& 5.66/\textbf{35.55} \\

1.0
& 4.46/20.57
& 7.50/42.41
& \textbf{5.88}/38.32
& \textbf{5.47}/35.75 \\
\hline
\multicolumn{5}{l}{\textit{(b) Reference SNR sensitivity ($\alpha=0.5$)}} \\
\hline
Reference
& \multicolumn{2}{c|}{DNS3}
& \multicolumn{2}{c}{WHAM!} \\
& HuBERT-CTC & Whisper
& HuBERT-CTC & Whisper \\
\hline

$\Delta=0$ dB
& 3.34/13.64
& \textbf{3.54}/13.90
& 7.17/39.86
& 6.15/37.43 \\

$\Delta=2.5$ dB
& 3.35/13.64
& 3.57/13.85
& 7.00/39.72
& 6.40/\textbf{36.06} \\

$\Delta=5$ dB
& \textbf{3.28}/13.80
& 3.69/\textbf{13.67}
& 6.97/\textbf{39.40}
& \textbf{5.90}/36.40 \\

$\Delta=10$ dB
& 3.31/\textbf{13.49}
& 3.71/13.68
& \textbf{6.84}/40.02
& 6.27/36.17 \\
\hline
\end{tabular}
\end{table}
\section{Experimental Results}
\subsection{ASR Performance and Objective Analysis}
Table~\ref{tab:main_wer} compares RepMAP with TFhybrid-PT and RepMSE across two SE architectures, three ASR backends, two noise sources, and two SNR ranges. With $\alpha=0.5$, RepMAP generally reduces WER across the evaluated conditions. The gains are more pronounced with unseen ASR backends. For example, with TF-GridNet under DNS3 noise at SNRs of $[-5,15]$ dB, RepMAP reduces Whisper WER from 4.43\% to 3.69\% (16.7\% relative reduction), compared with a reduction from 3.35\% to 3.28\% for HuBERT-CTC. Similar gains are observed with CoFi-Lite, where Whisper WER under DNS3 noise at SNRs of $[-15,5]$ dB decreases from 18.78\% to 16.67\%. The absolute WER reductions are often larger under WHAM! noise, indicating benefits under noise-source mismatch.

Table~\ref{tab:loss_ablation} compares different training objectives on TF-GridNet, with RepMAP achieving the lowest WER across all four test conditions. Since Whisper large-v3 is not used to construct the training objective, its results demonstrate that the gains extend beyond the HuBERT teacher.  RepMAP outperforms TFhybrid-MAP, suggesting that the benefits of MAP training depend on the space in which the prior is imposed. Comparing PT-RepMSE with RepMSE shows that ASR fine-tuning yields more effective representations for supervision. Prior-RepMSE substantially degrades HuBERT-CTC WER, indicating that the prior term cannot replace clean-reference representation matching.

\subsection{Prior Sensitivity Analysis}
Table~\ref{tab:prior_sensitivity}(a) shows that a moderate prior weight provides the most consistent WER for the training-matched HuBERT-CTC backend. Under simultaneous noise and backend mismatch, larger weights often improve WER, although the trend depends on the backend and SNR. Thus, $\alpha=0.5$ provides a balanced default, while larger values benefit selected mismatched conditions.

Table~\ref{tab:prior_sensitivity}(b) shows that the choice of reference SNR has a less pronounced effect within the partially attenuated range. Under DNS3 noise, WER varies only slightly and non-monotonically across the tested $\Delta$ values. Under WHAM! noise, however, the unattenuated reference ($\Delta=0$ dB) consistently yields higher WER than the +5-dB reference. This indicates that attenuating the reference noise is beneficial under noise-source mismatch, although the precise attenuation level is less critical within the tested range.

We further explore adaptive reference selection based on input SNR and CTC-loss feedback, including validation-level updates and sample-wise selection. None of these strategies yields consistent improvements over the fixed 5-dB setting. The adaptive strategies also provide no further gains when the training SNR range is shifted to $[-15,5]$ dB. Taken together, these findings suggest that a partially noisy reference provides an effective representation-space anchor, without requiring finely tuned or adaptive noise attenuation in the evaluated settings.

\begin{figure}[t]
\centering
\begin{minipage}[t]{0.49\columnwidth}
    \centering
    \includegraphics[width=\linewidth]{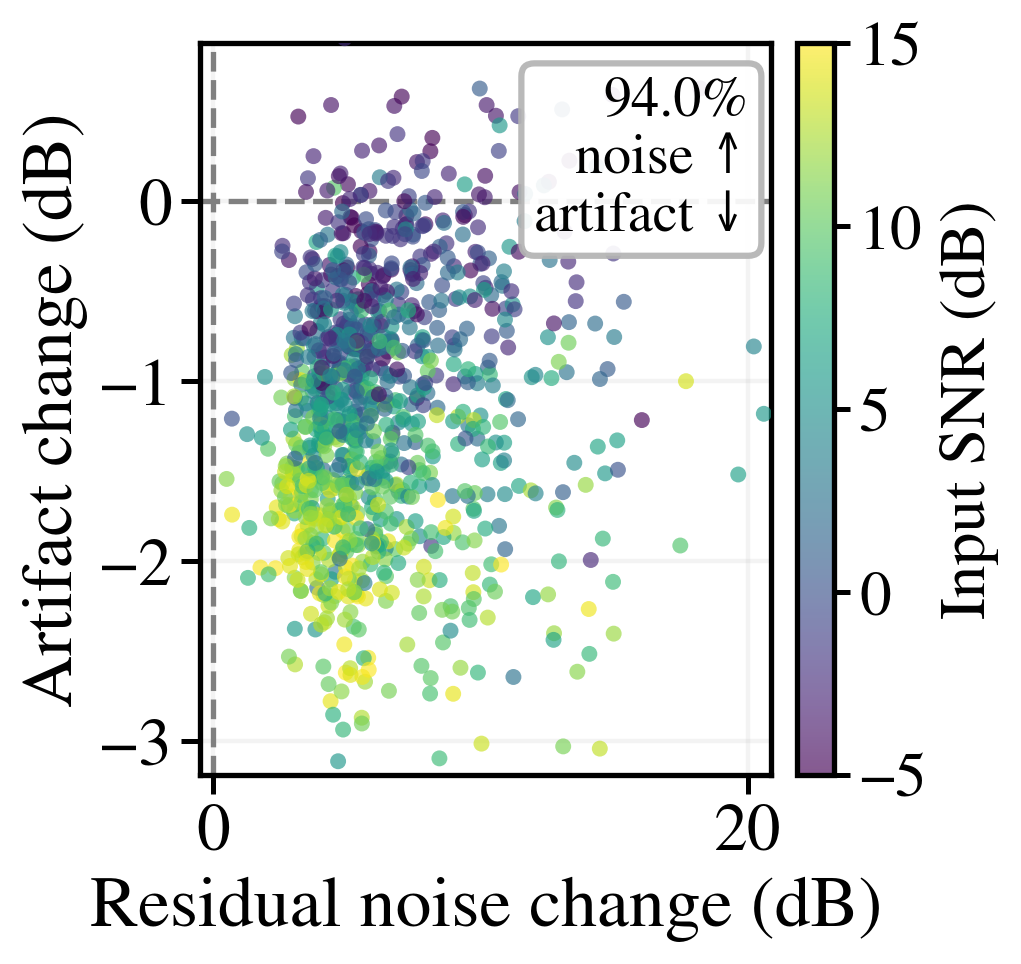}

    {\footnotesize (a) DNS3}
\end{minipage}
\hfill
\begin{minipage}[t]{0.49\columnwidth}
    \centering
    \includegraphics[width=\linewidth]{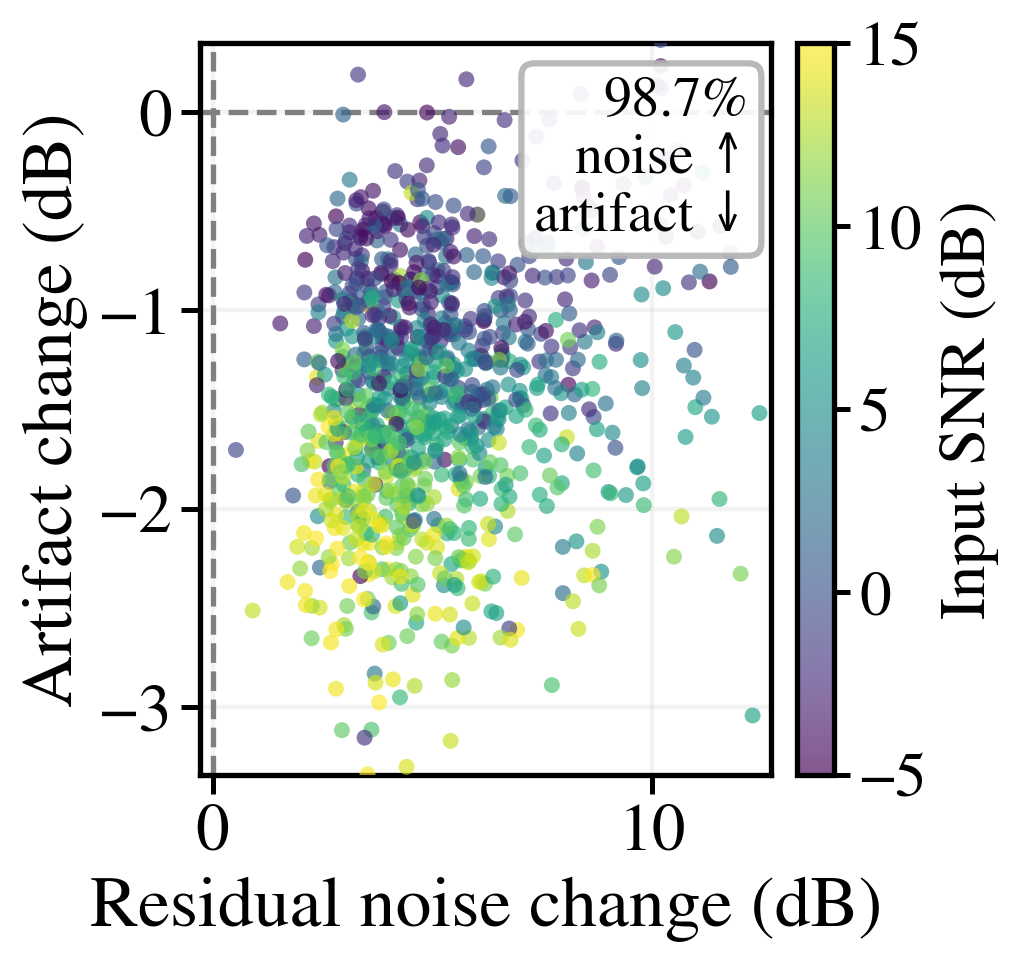}

    {\footnotesize (b) WHAM!}
\end{minipage}
\caption{Residual-noise versus artifact changes for TF-GridNet on DNS3 and WHAM! test sets at SNRs sampled from $[-5,15]$ dB.}
\label{fig:noise_artifact}
\end{figure}

\subsection{Noise--Artifact Analysis}

To analyze the enhancement changes induced by RepMAP, we decompose the TF-GridNet outputs trained with RepMAP and RepMSE into target speech, residual noise, and artifacts using orthogonal projections~\cite{ochiai2024ABSDR}:
\begin{equation}
\begin{aligned}
\hat{\mathbf{s}}^{(m)}
={}&
\underbrace{P_s\hat{\mathbf{s}}^{(m)}}_{\mathbf{s}_{\mathrm{target}}}
+\underbrace{(P_{s,n}-P_s)\hat{\mathbf{s}}^{(m)}}_{\mathbf{e}_{\mathrm{noise}}}+\underbrace{(I-P_{s,n})\hat{\mathbf{s}}^{(m)}}_{\mathbf{e}_{\mathrm{artifact}}},
\end{aligned}
\label{eq:noise_artifact_decomp}
\end{equation}
where $m\in\{\mathrm{RepMAP},\mathrm{RepMSE}\}$ denotes the training objective, and $P_s$ and $P_{s,n}$ project onto the clean speech subspace and the joint clean speech and noise subspace, respectively. For each test utterance, the normalized component energies and their differences between the two strategies are defined as
\begin{equation}
\begin{aligned}
E_k^{(m)}
&=10\log_{10}
\frac{\|\mathbf{e}_k^{(m)}\|_2^2}
{\|\mathbf{s}\|_2^2},\\
\Delta E_k&=E_k^{(\mathrm{RepMAP})}
-E_k^{(\mathrm{RepMSE})},
\end{aligned}
\label{eq:noise_artifact_energy}
\end{equation}
where $k\in\{\mathrm{noise},\mathrm{artifact}\}$.

Fig.~\ref{fig:noise_artifact} shows that increased residual noise energy ($\Delta E_{\mathrm{noise}}>0$) accompanies reduced artifact energy ($\Delta E_{\mathrm{artifact}}<0$) in 94.0\% of DNS3 and 98.7\% of WHAM! test utterances. These results illustrate that RepMAP generally shifts the composition of enhancement errors toward lower artifact energy, which provides a signal-domain interpretation of the WER improvements across ASR backends. This trade-off is consistent with the partially noisy prior, which tempers clean-reference matching and helps reduce artifacts introduced during noise suppression.

\section{Conclusion}
We propose RepMAP, an objective that combines clean-reference representation matching with a conditional prior derived from a partially noisy reference. Experiments demonstrate WER improvements over representation MSE across enhancement architectures and noise conditions, and noise-artifact analysis provides complementary evidence of reduced processing artifacts. The recognition gains extend to unseen ASR backends, without modifying the recognizers or introducing additional inference computation.

\bibliographystyle{IEEEtran}
\bibliography{references}

\end{document}